\documentclass[pdftex]{aastex631}

\usepackage{CJK}
\usepackage{multirow}
\usepackage{makecell}
\usepackage{graphicx}
\usepackage{rotating}
\usepackage{float}
\usepackage{booktabs}

\begin{document}
\begin{CJK*}{UTF8}{gbsn}
\title{Massive Companions to {\it APOGEE} Evolved Stars: Joint Orbital Constraints from {\it Gaia} Astrometry and Radial Velocities}

\shorttitle{Massive Companions to {\it APOGEE} Evolved Stars}
\shortauthors{Shen et al.}

\author{Xianjin Shen}
\affiliation{Purple Mountain Observatory, Chinese Academy of Sciences, Nanjing 210023, People’s Republic of China; xuye@pmo.ac.cn}
\affiliation{School of Astronomy and Space Science, University of Science and Technology of China, Hefei 230026, People's Republic of China}

\author{Ying-Jie Li}
\affiliation{Purple Mountain Observatory, Chinese Academy of Sciences, Nanjing 210023, People’s Republic of China; xuye@pmo.ac.cn}
\affiliation{State Key Laboratory of Radio Astronomy and Technology, Purple Mountain Observatory, Chinese Academy of Sciences, 10 Yuanhua Road, Nanjing 210023, China}
\affiliation{School of Astronomy and Space Science, University of Science and Technology of China, Hefei 230026, People's Republic of China}

\author{Zehao Lin}
\affiliation{Purple Mountain Observatory, Chinese Academy of Sciences, Nanjing 210023, People’s Republic of China; xuye@pmo.ac.cn}
\affiliation{State Key Laboratory of Radio Astronomy and Technology, Purple Mountain Observatory, Chinese Academy of Sciences, 10 Yuanhua Road, Nanjing 210023, China}
\author{Dejian Liu}
\affiliation{College of Mathematics and Physics, China Three Gorges University, Yichang 443000, People's Republic of China}
\affiliation{Center for Astronomy and Space Sciences, China Three Gorges University, Yichang 443000, People's Republic of China}
\author{Yan Sun}
\affiliation{Purple Mountain Observatory, Chinese Academy of Sciences, Nanjing 210023, People’s Republic of China; xuye@pmo.ac.cn}
\affiliation{State Key Laboratory of Radio Astronomy and Technology, Purple Mountain Observatory, Chinese Academy of Sciences, 10 Yuanhua Road, Nanjing 210023, China}
\affiliation{School of Astronomy and Space Science, University of Science and Technology of China, Hefei 230026, People's Republic of China}
\author{Jingjing Li}
\affiliation{Purple Mountain Observatory, Chinese Academy of Sciences, Nanjing 210023, People’s Republic of China; xuye@pmo.ac.cn}
\affiliation{State Key Laboratory of Radio Astronomy and Technology, Purple Mountain Observatory, Chinese Academy of Sciences, 10 Yuanhua Road, Nanjing 210023, China}
\affiliation{School of Astronomy and Space Science, University of Science and Technology of China, Hefei 230026, People's Republic of China}

\author{Kangteng Chang}
\affiliation{College of Mathematics and Physics, China Three Gorges University, Yichang 443000, People's Republic of China}
\affiliation{Center for Astronomy and Space Sciences, China Three Gorges University, Yichang 443000, People's Republic of China}
\author{Yao Huang}
\affiliation{College of Mathematics and Physics, China Three Gorges University, Yichang 443000, People's Republic of China}
\affiliation{Center for Astronomy and Space Sciences, China Three Gorges University, Yichang 443000, People's Republic of China}

\author{Ye Xu}
\affiliation{Purple Mountain Observatory, Chinese Academy of Sciences, Nanjing 210023, People’s Republic of China; xuye@pmo.ac.cn}
\affiliation{State Key Laboratory of Radio Astronomy and Technology, Purple Mountain Observatory, Chinese Academy of Sciences, 10 Yuanhua Road, Nanjing 210023, China}
\affiliation{School of Astronomy and Space Science, University of Science and Technology of China, Hefei 230026, People's Republic of China}
\affiliation{Xinjiang Astronomical Observatory, Chinese Academy of Sciences, Urumqi, Xinjiang, 830011, People's Republic of China}

\correspondingauthor{Ye Xu}
\email{xuye@pmo.ac.cn}

\begin{abstract}
Quiescent binaries containing stellar-mass black holes or neutron stars are difficult to detect through traditional electromagnetic observations. We combine {\it Gaia} DR4 astrometry and multi-epoch radial velocities with evolved-star masses from the StarFlow catalog based on the Apache Point Observatory Galactic Evolution Experiment ({\it APOGEE}) to perform joint orbital analyses of evolved-star binaries. We construct a high-reliability sample of 12,228 binaries and validate the orbital solutions using independent {\it APOGEE} visit RV measurements, yielding a median absolute residual of $0.10\,\mathrm{km\,s^{-1}}$ and a Normalized Median Absolute Deviation (NMAD) of $0.10\,\mathrm{km\,s^{-1}}$. From this sample, we identify 70 potential massive dark companion candidates with $M_2>2\,M_\odot$ (i.e., $M_{2,max}=6.16^{+2.94}_{-1.50}\,M_\odot$), including 11 candidates in the putative $3$--$5\,M_\odot$ mass-gap region. These candidates are predominantly found in long-period systems ($P_{\rm orb}>100\,\mathrm{d}$), providing new targets for studies of compact-object populations and formation.

\end{abstract}


\section{Introduction} 
\label{sec:introduction}
Stars are the fundamental building blocks of galaxies, and more than half reside in binary systems \citep{hgc+20}. Their ubiquity and complex interactions introduce significant uncertainties into our understanding of stellar evolution \citep{l12,mb24}. Black holes and neutron stars, formed in the final stages of massive-star evolution, provide important probes of binary interactions, compact-object formation, and their population properties.

Most known stellar-mass black holes in the Milky Way have been discovered through accretion-powered emission in X-ray binaries \citep[e.g.,][]{rm06,cj14,ccm+16}, while gravitational-wave observations have revealed merging binary black holes \citep[e.g.,][]{aaa+23}. However, these detection channels primarily probe actively accreting systems and compact binaries at merger, respectively, and thus provide an incomplete census of the Galactic compact-binary population. In particular, quiescent binaries with little or no mass transfer remain difficult to detect, although binary population synthesis studies predict that they may be common in the Milky Way \citep[e.g.,][]{ml17,bcl17,sl+19,wlw+20}.

Astrometric observations offer an independent means of identifying unseen companions through their gravitational effects on visible stars. Combining {\it Gaia} Data Release 3 (DR3; \citealt{DR3+23}) Non-Single Star (NSS) solutions with ground-based radial velocity (RV) measurements led to the discoveries of two quiescent black hole candidates, {\it Gaia} BH1 \citep{BH1+23,csc+23} and {\it Gaia} BH2 \citep{BH2+23}, as well as more than 20 wide-orbit neutron star candidates \citep{esr+24,erh+24}. Using pre-release {\it Gaia} DR4 astrometry, \cite{BH3+24} subsequently discovered {\it Gaia} BH3, a quiescent black hole candidate with a mass of approximately $33\,M_{\sun}$. The recently released {\it Gaia} DR4 \citep{gaiadr4} provides astrometric orbital solutions for approximately six million binaries \citep{gaiadr4binary}, more than an order of magnitude larger than the DR3 sample. A dedicated search further identified 26 high-confidence black hole binaries, including 23 new discoveries \citep{DR4BH}. These advances provide an unprecedented opportunity to systematically search for dark compact companions in large binary samples.

Evolved-star binaries are particularly promising targets for such searches. Both {\it Gaia} BH2 and {\it Gaia} BH3 have red giant companions \citep{BH2+23,BH3+24}. Other studies have reported potential compact companions in evolved-star systems, including a potential $3.3\,M_\odot$ mass-gap black hole \citep{sci19}, the quiescent candidate LAMOST BH \citep{wzf+24}, and a red giant binary containing a potential ultramassive neutron star \citep{zwx+26}. More recently, \cite{mre+26} developed a Bayesian forward-modeling framework using {\it Gaia} DR3 astrometric and RV diagnostics, identifying 389 potential black hole companion systems among 21,028 red giants. These results highlight the potential of evolved stars as tracers of the Galactic quiescent compact-object population.

Reliable mass estimates for evolved stars are essential for constraining the masses of their unseen companions. Asteroseismology provides precise stellar masses by exploiting stellar oscillations \citep[e.g.,][]{cm13,pzt+25}, but its application is limited by the availability of long-term, high-quality photometric observations. To extend asteroseismic mass calibration to larger spectroscopic samples, \cite{shi+24,shl+25} developed StarFlow, a probabilistic machine-learning framework based on normalizing flows. Its predecessor achieved a standard deviation of $\sim$ 12\% in its mass predictions \citep{shi+24}. Building on this work, StarFlow uses {\it APOGEE} stellar parameters and chemical abundances \citep{sdss+26,apogee25}, trained on the APOKASC-3 \citep{pzt+25} and APO-K2 \citep{szs+24} asteroseismic samples, to provide posterior mass and age estimates for nearly $3.8\times10^5$ evolved stars in APOGEE DR19.

In this context, we combine {\it Gaia} astrometric orbital solutions, multi-epoch RV measurements, and StarFlow mass estimates to systematically search for massive dark companions in evolved-star binaries. We further use independent multi-epoch {\it APOGEE} RV measurements to validate the derived orbital solutions. 

The remainder of this paper is organized as follows. Section~\ref{sec:data} describes the samples and data sources. Section~\ref{sec:results} presents the joint-fitting method and orbital solutions. Section~\ref{sec:massive} discusses the potential massive dark companions and their properties. Finally, Section~\ref{sec:summary} summarizes our main conclusions.

\section{Data} \label{sec:data}

Following \cite{shl+25}, we selected sources from the StarFlow catalog based on {\it APOGEE} DR19 \citep{sdss+26}, with $\texttt{training density}>3\times10^9$ to exclude poorly sampled regions of the training space. We then cross-matched this sample with {\it Gaia} DR4, obtaining 346,478 evolved stars. Subsequently, we cross-matched these sources with the {\it Gaia} DR4 binary orbital solution catalog ($\texttt{nss\_two\_body\_orbit}$; \citealt{gaiadr4binary}). We excluded 51 sources with $\texttt{NSS\_solution\_type}$ associated with SB2 systems, leaving 21,907 sources with available binary orbital solutions.

To perform a joint analysis of astrometry and RV data, we further retrieved the multi-epoch astrometric and spectroscopic observations for these binary sources. Only one source lacked the corresponding epoch RV measurements. The {\it Gaia} multi-epoch astrometric data include transit identifiers, CCD identifiers, Barycentric Coordinate Time (TCB), along-scan (AL) positions and their formal uncertainties, AL parallax factors at the corresponding epochs, scan position angles, and AGIS per-CCD quality flags \citep{AGIS+26}. For the astrometric fitting, we retained only AL measurements with the AGIS quality flag $\texttt{used\_by\_agis\_al}$ set to true.

The {\it Gaia} multi-epoch RV data include the observation times, RV measurements, measurement uncertainties, velocity validity flags, and associated quality-control information for each transit. We selected valid RV measurements based on their velocity validity flags. All observation times were expressed in TCB and Julian Dates (JD, in days), with a reference epoch of $T_{\rm ref}=2457936.875\,\mathrm{JD}$ (J2017.5).

Finally, to independently assess the reliability of the joint orbital solutions and investigate potential systematic biases, we also incorporated visit-level RV measurements from {\it APOGEE} DR17 \citep{aaa+22} and DR19 \citep{apogee25}.

Before performing the joint orbital fitting, we examined
the {\it APOGEE} visit data for all 21,907 candidate
sources. We identified 55 sources that showed two or
more velocity components in at least one visit and
excluded them from the subsequent analysis, leaving
21,852 sources for joint fitting.

\section{Results}
\label{sec:results}
\subsection{Joint Orbit Analysis}

We constructed separate Keplerian models for the along-scan (AL) astrometric measurements and RV measurements, and performed a joint fit within a unified framework. We used nonlinear least-squares optimization to determine the orbital period $P_{orb}$, eccentricity $e$, inclination $i$, argument of periastron $\omega$, longitude of the ascending node $\Omega$, and orbital phase. The remaining linear parameters were solved analytically using the variable projection method. To account for additional scatter beyond the observational uncertainties, we introduced separate jitter terms, $j_{\rm AL}$ and $j_{\rm RV}$, for the AL and RV data, respectively. Their optimal values were determined using the profile likelihood method:

\begin{equation}
\mathrm{NLL}(j) = \sum_i \frac{r_i^{2}}{\sigma_i^{2}+j^{2}}
               + \sum_i \ln\!\left(\sigma_i^{2}+j^{2}\right),
\end{equation}
where $r_i$, $\sigma_i$, and $j$ denote the observational residual, measurement uncertainty, and additional noise term, respectively. The jitter terms were estimated independently for the two data sets to account for their different error characteristics.

In addition, the 2,236 sources with $\texttt{nss\_solution\_type=SB1/SB1ScanAngleK1/SB1ScanAngleK12}$ generally have relatively low astrometric signal-to-noise ratios. Hereafter, we refer to these sources collectively as the SB1 sample and the remaining sources as the non-SB1 sample. We therefore adopted a grid-search approach to estimate their orbital inclinations $i$ and longitudes of the ascending node $\Omega$. During the fitting, we fixed the spectroscopic orbital parameters $P$, $e$, $\omega$, and $T_p$ to the values provided by the spectroscopic orbital solutions \citep{gdm+25}. We then performed a two-dimensional grid search over $i$ and $\Omega$ \citep{sd10}. At each grid point, the photocenter orbital semimajor axis $a_{\rm phot}$ and the other astrometric parameters were simultaneously determined using linear least squares. The best-fitting orbital parameters were identified by minimizing $\chi^2$ \citep[e.g.,][]{wh09}.

We calculated the companion masses using the binary mass function, which relates the orbital parameters to the masses of the primary and secondary components and the orbital inclination:

\begin{equation}
f(M)=\frac{P_{orb} K_1^3}{2\pi G}(1-e^2)^{3/2}
=\frac{M_2^3\sin^3 i}{(M_1+M_2)^2},
\end{equation}
where $P_{orb}$, $e$, and $K_1$ are the orbital period, orbital eccentricity, and RV semi-amplitude of the primary star, respectively. The orbital inclination is denoted by $i$, while $M_1$ and $M_2$ represent the primary and companion masses, respectively. $G$ is the gravitational constant.

\subsection{Data Quality Flags and Fitting Results}
\begin{figure}
    \centering
    \includegraphics[width=0.99\linewidth]{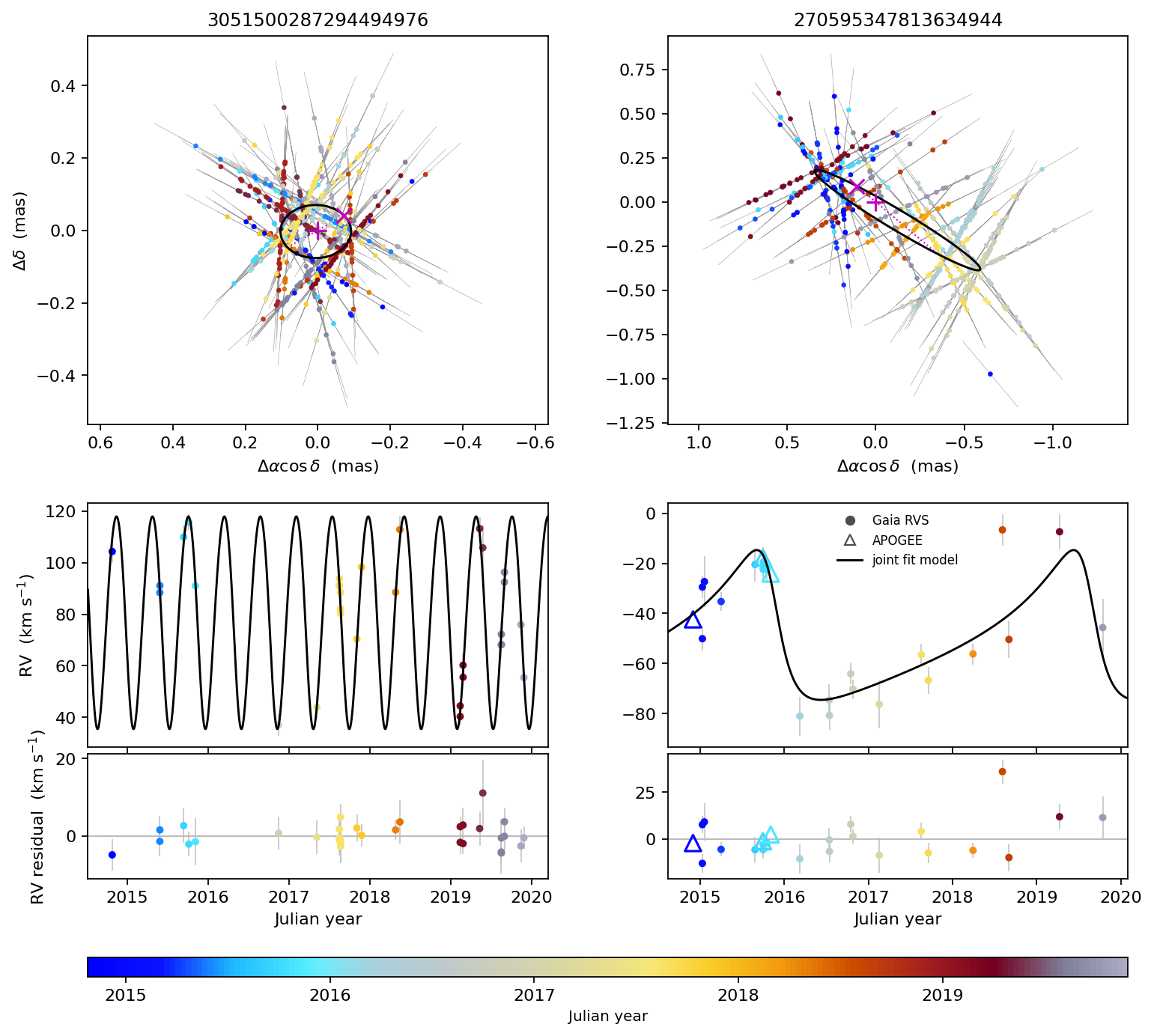}
    \caption{Examples of the joint astrometric and radial-velocity analysis for the two most massive companions in the gold sample. Left: 3051500287294494976 (NSS solution type SB1, $M_2 = 6.16^{+2.94}_{-1.50}\,M\odot$); right: 270595347813634944 (Orbital, $M_2 = 4.49^{+1.55}_{-0.85}\,M\odot$). For each source the upper panel shows the photocentric orbit projected on the sky ($\Delta\alpha\cos\delta$, $\Delta\delta$ in mas): the individual AL measurements are shown as grey line segments, with points colour-coded by epoch (Julian year, see the colour bar at the bottom); the black ellipse is the best-fit orbit, the magenta plus marks the centre of mass, the magenta cross the pericentre, and the magenta dotted line the major axis. The middle panel shows the radial velocities as a function of time: {\it Gaia} RVS measurements are filled circles and {\it APOGEE} measurements open triangles, both with their uncertainties; the black curve is the best-fit RV model (the joint fit for the non-SB1 source, the SB1 solution for the SB1 source). The lower panel shows the RV residuals of the same model. The two lower panels share the same time axis. The left-hand source has no usable {\it APOGEE} visit.}
    \label{fig:orbit}
\end{figure}

We classified the fitting results according to their convergence status and parameter quality. The classification was performed using the $\texttt{fit\_quality}$ flag, following the order below:

\begin{itemize}
\item \texttt{not\_fitted}: the fitting failed;
\item \texttt{bad}: the fit did not converge, or $\chi^2_\mathrm{RV}/\nu \geq 3$;
\item \texttt{weak}: the orbital inclination is unavailable;
\item \texttt{orbit\_only}: the orbital solution is retained,
but the companion mass is not considered secure because
the RV semi-amplitude or the photocentric
orbital semimajor axis is not detected at $3\sigma$;
\item \texttt{good}: the fitting result does not meet any of the above criteria.
\end{itemize}

Among the 21,852 binary sources, 376 did not yield valid fitting results. This was mainly due to fewer than 5 available RV epochs or a fraction of AL observations accepted by AGIS below 30\%. The remaining 21,476 sources yielded orbital solutions, including 19,240 non-SB1 sources and 2,236 SB1 sources processed using the independent grid-search method.

Based on the $\texttt{fit\_quality}$ flags, 17,613 of the 21,476 fitted sources were classified as \texttt{good} (non-SB1: 15,928; SB1: 1,685), 2,582 as \texttt{orbit\_only} (non-SB1: 2,503; SB1: 79), 354 as \texttt{bad} (non-SB1: 95; SB1: 259), and 927 as \texttt{weak} (non-SB1: 714; SB1: 213). A representative subset of the fitted sources is presented in Table~\ref{tab:tableb1}.

For the successfully fitted non-SB1 sample, we further applied the following three criteria to assess the consistency between the official {\it Gaia} solutions and our joint-fitting results:

\begin{itemize}
\item \texttt{rv\_agree}:
$\left|\frac{\Delta f(M)}{f(M)}\right|
=\left|\frac{f_{joint}(M)-f(M)}{f(M)}\right|\leq25\%$.
Here, $f(M)$ is calculated by fixing the {\it Gaia} NSS orbital parameters and refitting $K_1$ using our RV data, while $f_{joint}(M)$ is derived from the joint-fitting results. This criterion assesses the consistency of the mass functions obtained from the two orbital solutions. It excludes 2,358 sources, most of which have $\texttt{nss\_solution\_type}$ classified as \texttt{OrbitalPoorlyConstrained} or \texttt{Orbital}.

\item \texttt{astro\_agree}: $\big||a_{\rm phot}|_{\rm joint}/|a_{\rm phot}|-1\big|\leq 25\%$, and $|\Delta i|\leq 20^\circ$. This criterion excluded 128 sources. Most sources failing this criterion also have $\texttt{nss\_solution\_type}$ values of \texttt{OrbitalPoorlyConstrained} or \texttt{Orbital}.

\item \texttt{i\_err\_ok}: the uncertainty in the orbital inclination from the joint fit satisfies $\sigma_i\leq 30^\circ$. This criterion excluded one source.
\end{itemize}

For the non-SB1 sample, we first required $\texttt{fit\_quality = good}$ and a relative uncertainty in the companion mass $M_2$ of less than 50\%. We then applied the three criteria described above. For the SB1 sample, which was not subjected to the full joint-fitting procedure, we required $\texttt{fit\_quality = good}$ and the same relative uncertainty limit on $M_2$. We additionally required the orbital inclination to be sufficiently far from its boundary values and the signal-to-noise ratio of the photocenter orbital semimajor axis to exceed 5. Finally, we obtained 11,112 reliable binaries from the main sample and 1,116 from the SB1 sample. Combining these two samples yielded a final catalog of 12,228 binaries, referred to as $\texttt{sample\_gold\_all\_starflow}$.

Figure~\ref{fig:orbit} shows the two binary systems with the most massive companions in our gold sample, illustrating the joint analysis of astrometric and RV data. The left panel shows source 3051500287294494976 (NSS solution type: SB1), with $M_2 = 6.16^{+2.94}_{-1.50}\,M\odot$, for which the inclination and longitude of the ascending node were determined using a grid search over $(i,\Omega)$. The right panel shows source 270595347813634944 (NSS solution type: Orbital), with $M_2 = 4.49^{+1.55}_{-0.85}\,M\odot$, obtained using the standard joint-fitting procedure.

\clearpage
\begin{longrotatetable}
\thispagestyle{empty}
\begin{table}
    \centering
    \setlength{\tabcolsep}{3pt}
    \caption{Results from the joint astrometric and radial-velocity analysis}
    \label{tab:tableb1}

\begin{tabular}{llccccccccc}
\toprule
Source ID & NSS solution type & $P_{orb}$ & $e$ & $i$ & $a_{\rm phot}$ & $\varpi$ & $M_1$ & $M_2$ & $|\Delta{\rm RV}^{\rm corr}|$ & Quality \\
 & & (d) & & (deg) & (mas) & (mas) & (M$_\odot$) & (M$_\odot$) & (km/s) & \\
(1) & (2) & (3) & (4) & (5) & (6) & (7) & (8) & (9) & (10) & (11) \\
\hline
3051500287294494976 & SB1 & $162.54\pm0.16$ & $0.069\pm0.028$ & $138.75\pm7.50$ & $0.098\pm0.008$ & $0.178\pm0.009$ & $1.40^{+0.88}_{-0.19}$ & $6.16^{+2.94}_{-1.50}$ & --- & good \\
270595347813634944 & Orbital & $1375.24\pm14.52$ & $0.536\pm0.047$ & $95.49\pm1.81$ & $0.618\pm0.027$ & $0.215\pm0.021$ & $1.73^{+1.93}_{-0.44}$ & $4.49^{+1.55}_{-0.85}$ & 1.84 & good \\
466992107632822656 & AstroSpectroSB1 & $444.33\pm1.54$ & $0.298\pm0.030$ & $125.63\pm5.76$ & $0.130\pm0.008$ & $0.127\pm0.009$ & $1.51^{+1.27}_{-0.23}$ & $2.37^{+0.77}_{-0.24}$ & --- & good \\
518527729455336064 & AstroSpectroSB1 & $6552.21\pm328.41$ & $0.757\pm0.009$ & $118.12\pm0.68$ & $3.071\pm0.018$ & $0.361\pm0.007$ & $1.16^{+0.49}_{-0.13}$ & $2.98^{+0.43}_{-0.12}$ & 0.05 & good \\
3213248210199573760 & SB1 & $951.90\pm25.53$ & $0.214\pm0.055$ & $26.25\pm3.75$ & $0.255\pm0.008$ & $0.121\pm0.009$ & $1.00^{+0.34}_{-0.34}$ & $2.00^{+0.62}_{-0.38}$ & --- & good \\
2107036532224298880 & AstroSpectroSB1 & $1537.98\pm7.04$ & $0.340\pm0.008$ & $50.41\pm0.52$ & $1.582\pm0.007$ & $0.931\pm0.006$ & $1.45^{+0.92}_{-0.30}$ & $2.00^{+0.53}_{-0.19}$ & 0.13 & good \\
37683119639307008 & Orbital & $570.56\pm6.48$ & $0.392\pm0.149$ & $129.59\pm10.23$ & $0.140\pm0.009$ & $0.349\pm0.011$ & $1.33^{+0.70}_{-0.15}$ & $0.39^{+0.11}_{-0.09}$ & --- & good \\
65151394001965440 & OrbitalPoorlyConstrained & $2796.71\pm196.91$ & $0.251\pm0.035$ & $107.27\pm1.15$ & $1.407\pm0.020$ & $1.063\pm0.012$ & $1.39^{+0.81}_{-0.24}$ & $0.52^{+0.16}_{-0.06}$ & 0.10 & good \\
10115854868677504 & OrbitalPoorlyConstrained & $2350.99\pm558.44$ & $0.535\pm0.182$ & $72.08\pm13.81$ & $0.239\pm0.016$ & $0.267\pm0.011$ & $1.22^{+0.50}_{-0.03}$ & $0.16^{+0.18}_{-0.15}$ & 0.12 & orbit\_only \\
36841924524592128 & OrbitalPoorlyConstrained & $5845.26\pm2773.48$ & $0.474\pm0.176$ & $108.40\pm2.17$ & $1.789\pm0.046$ & $1.180\pm0.012$ & $1.42^{+0.88}_{-0.25}$ & $0.31^{+0.11}_{-0.03}$ & 0.00 & good \\
\hline
\end{tabular}

\vspace{0.3cm}

\begin{minipage}{0.98\linewidth}
\footnotesize
\noindent\textbf{Notes.} Columns give the {\it Gaia} DR4 source identifier, the NSS solution type, orbital period $P_{orb}$, eccentricity $e$, inclination $i$, photocentric semi-major axis $a_{\rm phot}$, parallax $\varpi$, primary mass $M_1$ (StarFlow), companion mass $M_2$ and the fit-quality flag. Rows 1--2 are the two most massive companions in the gold sample; rows 3--4 are gold-sample systems with $2 \le M_2 < 3\,$M$_\odot$; rows 5--6 are gold-sample systems with $1 \le M_2 < 2\,$M$_\odot$; rows 7--8 and 10 have fit\_quality=good but do not pass the gold selection (rows 7 and 10 fail rv\_agree, row 8 fails astro\_agree); row 9 is an example of a lower-quality fit (orbit\_only). $P$, $e$, $i$, $a_{\rm phot}$ and $\varpi$ are taken from the joint fits, except for SB1; $M_1$ is the StarFlow mass; $M_2$ is derived in this work. The $|\Delta{\rm RV}^{\rm corr}|$ values
represent the median absolute residuals after applying both
the release-specific and source-specific
zero-point corrections. The full table is available in machine-readable form in the online journal.
\end{minipage}

\end{table}
\end{longrotatetable}
\clearpage

\subsection{Validation with APOGEE Visit Radial Velocities}

{\it APOGEE} is an independent ground-based near-infrared spectroscopic survey. Its observations are independent of {\it Gaia} RVS in terms of the telescope, wavelength coverage, and data-processing pipeline. Moreover, {\it APOGEE} RV data were not used in our orbital fitting. 
They therefore provide an independent test
of the time-dependent RV variations predicted
by our orbital models, after accounting for
possible constant velocity offsets between
the {\it APOGEE} measurements and the model
predictions.

We used the multi-epoch RV measurements from the SDSS {\it APOGEE} DR17 and DR19 $\texttt{allVisit}$ catalogs to validate our joint-fitting results. Based on the official STARFLAG flags, we excluded measurements marked as $\texttt{RV\_FAIL}$, $\texttt{RV\_REJECT}$, $\texttt{RV\_SUSPECT}$, or $\texttt{LOW\_SNR}$, as well as missing values. No additional SNR threshold was applied. 

For each {\it APOGEE} visit, we calculated the residual after applying both the release-specific and source-specific zero-point corrections:
\begin{equation}
\Delta{\rm RV}_{s,k}^{\rm corr}
=
{\rm RV}_{{\rm APOGEE},s,k}(t_k)
-
{\rm RV}_{{\rm model},s}(t_k)
-
\delta_{{\rm DR}(k)}
-
\delta_s,
\end{equation}
where ${\rm RV}_{{\rm model},s}(t_k)$ is the RV predicted by extrapolating the {\it Gaia} orbital solution to the corresponding {\it APOGEE} observation time. The release-specific zero-point offset $\delta_{\rm DR}$ was estimated separately for DR17 and DR19 as the median of the source-level median residuals within each release, with equal weight assigned to each source. For sources with two or more available visits, the additional source-specific offset $\delta_s$ was estimated as the arithmetic mean of the release-corrected residuals across all available visits. For sources with only one visit, we set $\delta_s=0$ and applied only the release-specific correction.

We obtained valid {\it APOGEE} measurements for 14,235 sources among the successfully fitted sample, with a total of 49,454 visits. The median number of visits per source is 3, and the maximum is 65. Among these sources, 3,288 have only one visit.

To examine the residual global offset, we first applied the release-specific zero-point corrections and calculated the arithmetic mean of the resulting visit-level residuals for each source. The median of these source-level mean residuals is $-0.004\,\mathrm{km\,s^{-1}}$, with an NMAD of $0.63\,\mathrm{km\,s^{-1}}$. 
These statistics describe the distribution of
source-level mean residuals before applying the
source-specific corrections and are distinct from
the source-level median absolute residual statistics
reported in Table~\ref{tab:apogee_rv}.

The source-level residual statistics, based on the
median absolute corrected RV residual across visits
for each source, are presented in Table~\ref{tab:apogee_rv}.
The table includes the full multi-visit sample, the
subsamples divided by $\texttt{fit\_quality}$, and
the $\texttt{fit\_quality}=\texttt{good}$ sources
binned by $M_2$. Overall, the $\texttt{fit\_quality}=\texttt{good}$
sample exhibits smaller RV residuals, while the other
quality classes generally show larger residuals and
greater scatter. Within the $\texttt{fit\_quality}=\texttt{good}$
sample, the residual scatter generally increases toward
higher companion masses, although this trend is not
strictly monotonic.

The final gold sample exhibits the smallest RV residuals among the different subsamples (see Table~\ref{tab:apogee_rv}), supporting the reliability of our sample classification. Among these 72 sources, 42 have matched
{\it APOGEE} visits, including 36 sources
with at least two visits. Their residual statistics are also listed in the table and show noticeably greater scatter than those of the full gold sample. For these 36
multi-visit sources, 7 have median
$|\Delta RV^{corr}|>1\,\mathrm{km\,s^{-1}}$.  We examined the multi-epoch {\it APOGEE} data for each of them individually. The two exceptions are sources 490615149313106432 and 1261482923342617344, which exhibit substantial source-specific RV offsets of $-13.09$ and $-3.64\,\mathrm{km\,s^{-1}}$, respectively. After removing these offsets, their residual scatters decrease to 2.26 and $0.51\,\mathrm{km\,s^{-1}}$, respectively, indicating that their discrepancies are dominated by nearly constant velocity offsets rather than large visit-to-visit variations. The RV measurements of the other five sources are consistent with the model predictions within the observational uncertainties.

\begin{table}[htbp]
\centering
\caption{{\it APOGEE} RV Residual Statistics}
\label{tab:apogee_rv}
\setlength{\tabcolsep}{4.5pt}
\begin{tabular}{lrrrrrrrr}
\toprule

 & & & \multicolumn{4}{c}{
Distribution of per-source median
$|\Delta{\rm RV}^{\rm corr}|$
(km\,s$^{-1}$)
} & \multicolumn{2}{c}{Fraction} \\
\cmidrule(lr){4-7}\cmidrule(lr){8-9}
Sample & $N_{\rm src}$ & $N_{\rm visit}$ & mean & median & NMAD & 16--84\% & $<1$ & $<2$ \\
\midrule
All fitted sources & 10{,}947 & 46{,}166 & 0.50 & 0.11 & 0.12 & 0.03--0.62 & 90.0\% & 95.4\% \\
\texttt{fit\_quality}=good & 8{,}794 & 37{,}565 & 0.39 & 0.10 & 0.11 & 0.03--0.51 & 92.0\% & 96.8\% \\
\texttt{fit\_quality}=orbit\_only & 1{,}479 & 5{,}893 & 0.85 & 0.16 & 0.19 & 0.04--1.00 & 84.0\% & 91.3\% \\
\texttt{fit\_quality}=weak & 473 & 1{,}878 & 1.22 & 0.22 & 0.29 & 0.04--1.93 & 75.9\% & 84.8\% \\
\texttt{fit\_quality}=bad & 201 & 830 & 1.09 & 0.23 & 0.30 & 0.05--1.57 & 77.6\% & 86.6\% \\
Final gold sample & 6{,}105 & 26{,}422 & 0.34 & 0.10 & 0.10 & 0.03--0.43 & 93.8\% & 97.9\% \\
Initial gold sample ($M_2>2$) & 36 & 142 & 0.70 & 0.15 & 0.17 & 0.04--1.22 & 80.6\% & 94.4\% \\
\midrule
\multicolumn{9}{l}{\textit{\texttt{fit\_quality}=good: Binned by $M_2$ ($M_\odot$)}} \\
$[0.1,\,0.5)$ & 3{,}729 & 16{,}088 & 0.27 & 0.09 & 0.09 & 0.03--0.39 & 94.6\% & 98.2\% \\
$[0.5,\,1)$ & 3{,}706 & 15{,}645 & 0.41 & 0.10 & 0.11 & 0.03--0.52 & 92.0\% & 96.9\% \\
$[1,\,2)$ & 1{,}019 & 4{,}446 & 0.54 & 0.14 & 0.16 & 0.03--0.76 & 88.0\% & 94.6\% \\
$[2,\,3)$ & 95 & 350 & 1.02 & 0.18 & 0.21 & 0.04--1.36 & 82.1\% & 91.6\% \\
$[3,\,5)$ & 30 & 101 & 1.83 & 0.45 & 0.62 & 0.05--2.27 & 60.0\% & 80.0\% \\
$[5,\,30)$ & 49 & 184 & 0.89 & 0.29 & 0.39 & 0.08--1.63 & 71.4\% & 87.8\% \\
\bottomrule
\end{tabular}

\vspace{2pt}
\begin{minipage}{0.98\linewidth}
\footnotesize
\textit{Note.} The RV residuals are corrected for the release-specific zero-point offsets
($\delta_{\rm DR17}=+0.007$ and
$\delta_{\rm DR19}=-0.079\,\mathrm{km\,s^{-1}}$,
respectively) and the additional source-specific
constant offsets $\delta_s$, which are estimated as
the arithmetic mean of the release-corrected
visit-level residuals for each source. The model
RVs are extrapolated from the joint orbital solutions.
After applying both corrections, the per-visit
residuals are denoted by
$\Delta{\rm RV}_{s,k}^{\rm corr}$. For each source
with at least two {\it APOGEE} visits, we calculate
the median of $|\Delta{\rm RV}_{s,k}^{\rm corr}|$
across its visits and use it as the source-level
statistic. $N_{\rm src}$ and $N_{\rm visit}$ denote
the numbers of such sources and their visits,
respectively. Sources with only one {\it APOGEE}
visit are excluded from these statistics.
The mean, median, NMAD, and 16th--84th percentile
range describe the distribution of the per-source
median absolute residuals across sources. The
columns $<1$ and $<2$ give the fractions of sources
with per-source median absolute residuals below
1 and $2\,\mathrm{km\,s^{-1}}$, respectively.
The upper section presents results for different
subsamples and fitting-quality categories, while
the lower section shows the results for the
$\texttt{fit\_quality}=\texttt{good}$ sample binned
by companion mass $M_2$. The mass-binned statistics
include only sources with available companion-mass
estimates. High-mass solutions with
$\texttt{fit\_quality}=\texttt{good}$ that do not
satisfy the full gold-sample selection criteria
are treated as preliminary results and excluded
from the subsequent candidate analysis.
\end{minipage}
\end{table}

\subsection{Comparison with Previous Results}

As an external comparison, we cross-matched the sample of 21,028 Gaia DR3 red giants from \citealt{mre+26} (hereafter MH) with our final gold sample. This yielded 1,121 common sources. The primary masses from the two studies show good overall agreement. The median ratio of primary masses (this work/MH) is 0.993, with 86\% of the sources agreeing within 20\% and an NMAD of 0.055 dex. However, the median companion mass ratio is 0.728, indicating that our companion mass estimates are systematically lower by approximately 27\%, with an NMAD of 0.147 dex. Only 33\% of the sources have $|M_{2,\rm ours}/M_{2,\rm MH}-1|<20\%$, while 83\% agree within 50\%. Among the common sources, \cite{mre+26} identified 96 systems with $M_2>2\,M_\odot$, whereas our joint solutions yielded only 7. The orbital periods also show some differences. Their orbital-period median ratio is 1.088, and the correlation coefficient in logarithmic space is 0.69. Only 31\% of the sources have orbital periods that agree within 20\%. These results indicate that, although the primary mass estimates are generally consistent, noticeable differences remain in the orbital parameters and companion mass estimates.

It is worth noting that \cite{mre+26} inferred companion masses using Bayesian forward modeling based on {\it Gaia} DR3 summary diagnostics, including RUWE and RV scatter. Their approach marginalizes over unknown orbital parameters such as the inclination. In contrast, we derive orbital solutions by jointly fitting multi-epoch astrometric and RV data from {\it Gaia} DR4, and then calculate $M_2$ from the fitted orbital parameters and the mass function. The differences in $M_2$ may therefore arise from the different modeling frameworks, particularly the treatment of orbital parameters and prior assumptions. In addition, the longer observational baseline of {\it Gaia} DR4 may provide improved constraints on the orbital solutions.

\section{Potential Massive Dark Companions}
\label{sec:massive}
\begin{figure}
    \centering
    \includegraphics[width=0.9\linewidth]{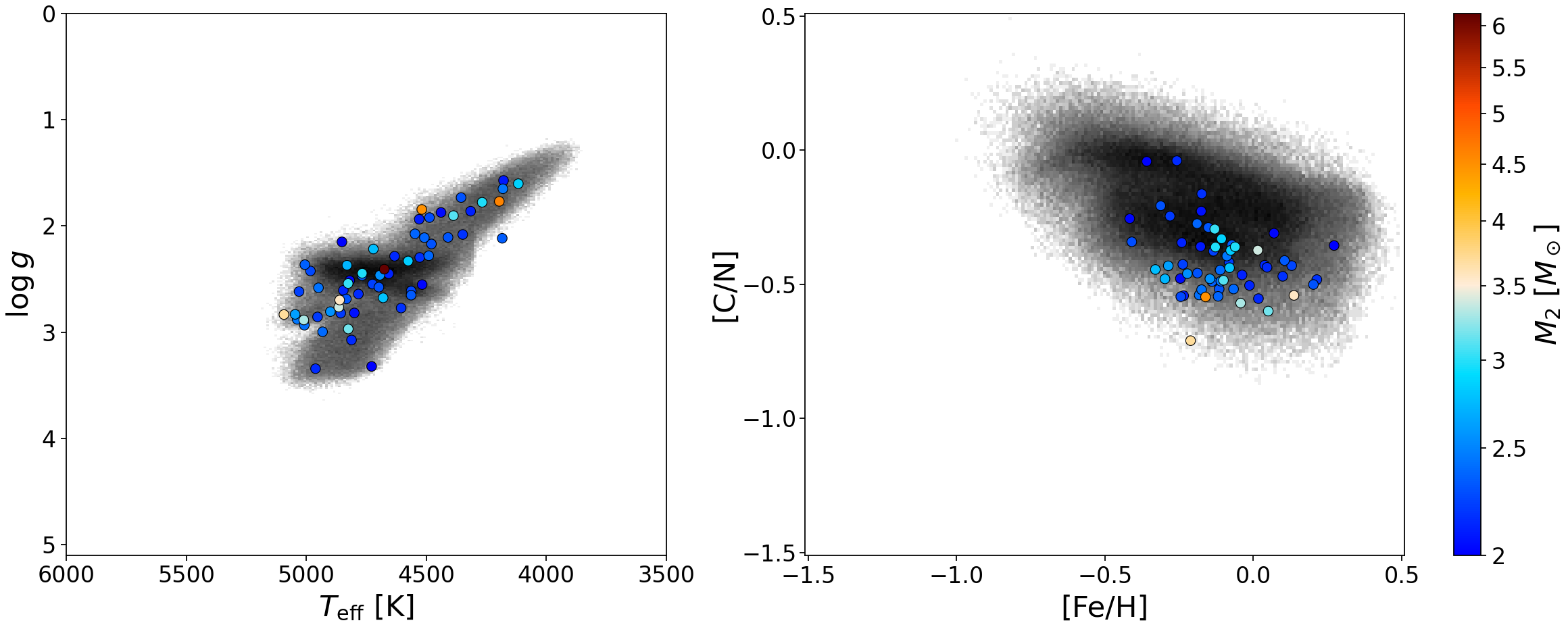}
    \caption{Distribution of sources potentially hosting massive dark companions ($M_2>2\,M_\odot$) in the {\it APOGEE} stellar-parameter space. Left: $T_{\rm eff}$--$\log g$ diagram; right: $[\mathrm{Fe/H}]$--$[\mathrm{C/N}]$ diagram. The gray density background represents the distribution of the adopted StarFlow sample with available {\it APOGEE} DR19 ASPCAP parameters \citep{apogee25}. Colored circles indicate sources with $M_2>2\,M_\odot$, with their colors representing $M_2$. A common color bar is used for both panels. Three sources lack $[\mathrm{C/N}]$ measurements in the ASPCAP catalog, including source 3051500287294494976 ($M_2\simeq6.16\,M_\odot$), which is therefore shown only in the left panel.}
    \label{fig:apo}
\end{figure}

\begin{figure}
    \centering
    \includegraphics[width=0.8\linewidth]{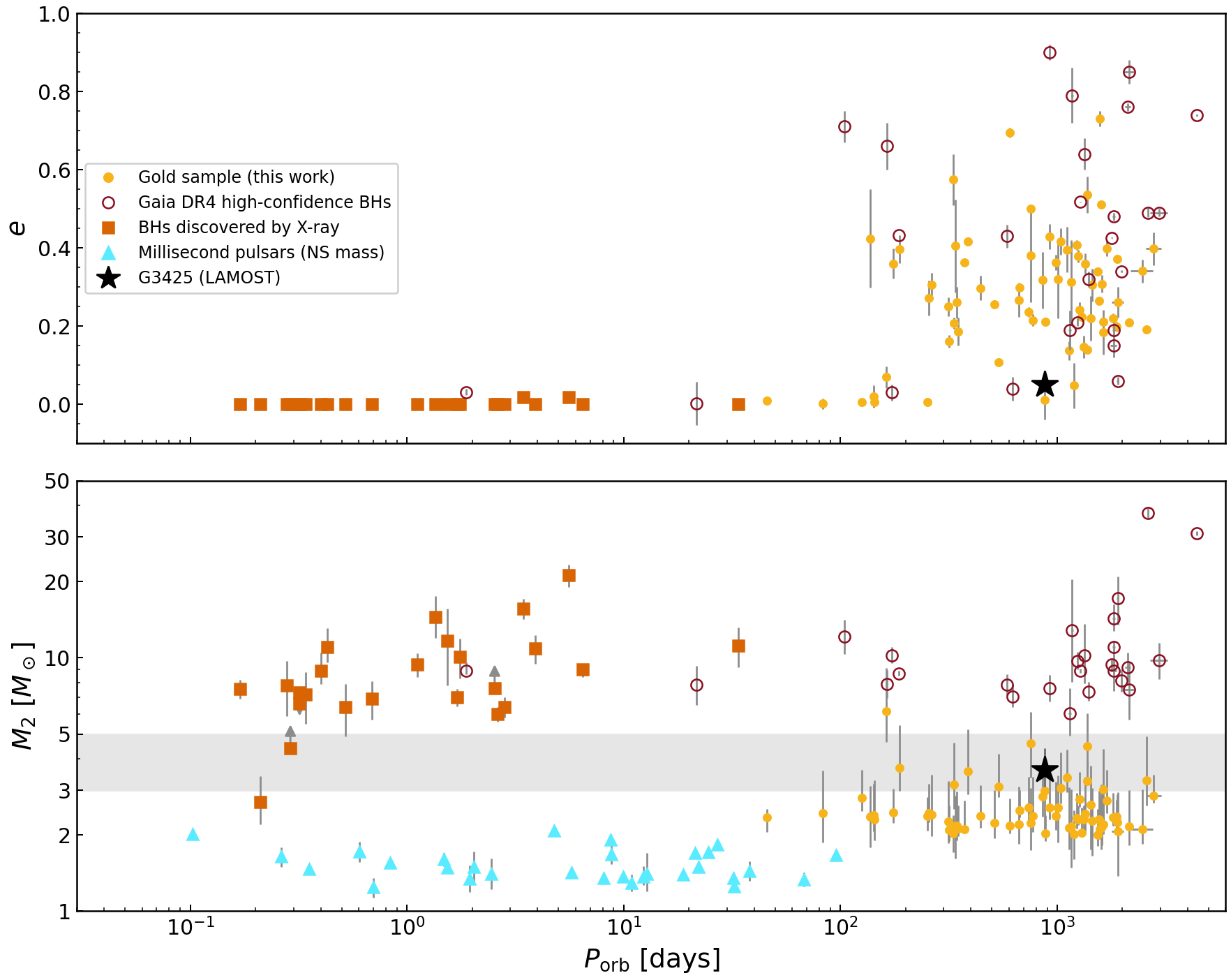}
    \caption{Comparison of potential massive dark companions with known compact objects in binaries in the $P_{\rm orb}$--$e$ (upper panel) and $P_{\rm orb}$--$M_2$ (lower panel) planes. Orange circles represent the 70 sources with $M_2>2\,M_\odot$ identified in this work. Dark red open circles denote the 26 high-confidence black hole binaries from {\it Gaia} DR4 \citep{DR4BH}. Orange squares represent 24 X-ray black holes compiled by \cite{wzf+24}, with arrows indicating two lower-limit measurements and one upper-limit measurement. The black star indicates the dormant black hole G3425 discovered by \citep{wzf+24}. Cyan triangles represent 30 millisecond pulsars from Freire's Neutron Star Mass Database (\url{https://www3.mpifr-bonn.mpg.de/staff/pfreire/NS_masses.html}). For these systems, the plotted masses correspond to the neutron stars themselves and are shown only in the $M_2$ panel; their eccentricities are not displayed. The gray shaded region indicates the $3$--$5\,M_\odot$ mass gap.}
    \label{fig:pm}
\end{figure}

For the gold-sample systems with companion masses
of $M_2>2\,M_\odot$, we initially identified 72
potential massive dark companion candidates.
However, we conservatively excluded {\it Gaia} DR4
sources 1261482923342617344 and 490615149313106432
because of their unusually large source-specific
RV offsets relative to the {\it Gaia}-based orbital
predictions, leaving 70 candidates for further
analysis.
Among the 70 candidates, 8 are SB1 sources, while the remaining 62 are non-SB1 sources. Figure~\ref{fig:apo} shows the distribution of 70 evolved-star primaries in the {\it APOGEE} stellar Hertzsprung--Russell diagram (left panel) and the $[\mathrm{C/N}]$--$[\mathrm{Fe/H}]$ abundance plane (right panel). The gray background shows the distribution of evolved stars selected from the APOGEE DR19-based StarFlow catalog for this work \citep{shl+25,apogee25}.

As shown in the left panel, the primary stars of our candidates are mainly distributed along the red giant branch (RGB), with some also located in the red clump (RC) region. Their effective temperatures are concentrated at $\sim$ $4100$--$5000$\,K, with surface gravities predominantly in the range $\log g\approx1.5$--$3.2$. The right panel shows that the metallicities of these stars are mainly distributed over $[\mathrm{Fe/H}]\approx-0.4$--$0.2$ dex, while their $[\mathrm{C/N}]$ values are primarily between $-0.6$ and $-0.2$ dex. Overall, the chemical abundance distribution of our targets is broadly consistent with that of the adopted StarFlow stellar population, with no significant deviations.

We further compare our massive companion candidates with known black hole binaries, pulsar binaries, and other well-known compact-object systems, as shown in Figure~\ref{fig:pm}. The upper panel shows the distribution of orbital eccentricity $e$ as a function of orbital period $P_{\rm orb}$. Our sample is concentrated at relatively long orbital periods ($P_{\rm orb}\gtrsim100$ d), with eccentricities mainly ranging from 0.1 to 0.6. It also includes a small number of nearly circular and highly eccentric systems. In contrast, known X-ray black hole binaries predominantly have shorter orbital periods and lower eccentricities. Our sample partially overlaps with the {\it Gaia} DR4 high-confidence black hole binaries \citep{DR4BH}, but exhibits distinct distributions in orbital period and eccentricity.

The lower panel of Figure~\ref{fig:pm} compares the companion mass $M_2$ as a function of orbital period for different types of binary systems. 11 sources in our sample fall within the conventional compact-object mass gap of $\sim$ $3$--$5\,M_\odot$. This region is generally considered to lie between the typical mass ranges of neutron stars and stellar-mass black holes \citep[e.g.,][]{opn+10,fsc+11}. Compared with known X-ray black hole binaries, our sample contains more candidates with relatively low-mass dark companions. Their companion masses are also generally higher than the typical masses of known millisecond pulsars.

In terms of orbital period, known pulsar and X-ray black hole binaries with $P_{\rm orb}<100$ d show a relatively clear mass separation, with neutron stars and black holes predominantly occupying opposite sides of the mass gap. At longer orbital periods ($P_{\rm orb}>100$ d), however, several candidates identified using {\it Gaia} DR4 in this work fall within the mass gap. Together with the recently identified {\it Gaia} DR4 black holes, these candidates appear to form a more continuous distribution in this region. This suggests that long-period compact-object systems may also populate the mass-gap region. 

Our 11 candidates further expand the observational sample in this mass range and provide new clues for investigating the mass distribution between neutron stars and black holes, as well as compact-object formation mechanisms. Further observations are needed to confirm the nature of these companions and verify their possible association with the compact-object mass gap.

\section{Summary}
\label{sec:summary}

In this work, we performed a joint astrometric and RV orbital analysis of evolved-star binaries using {\it Gaia} DR4 and {\it APOGEE} StarFlow data. We further searched for potential massive dark companions in these systems. Our main conclusions are summarized as follows:

\begin{enumerate}

\item We cross-matched the StarFlow evolved-star catalog ($N=346,478$) with the {\it Gaia} DR4 binary orbital solution catalog and identified 21,852 target binaries. After joint orbital fitting, including a grid-search approach for the SB1 sample, we obtained solutions for 21,476 sources. Based on fitting quality, consistency with the {\it Gaia} solutions, and companion mass uncertainties, we constructed a high-reliability gold sample of 12,228 binaries.

\item We validated the orbital solutions using independent {\it APOGEE} DR17 and DR19 visit-level RV measurements.  
For the 6,105 gold-sample sources with available {\it APOGEE} observations, the median absolute RV residual is $0.10\,\mathrm{km\,s^{-1}}$, with an NMAD of $0.10\,\mathrm{km\,s^{-1}}$. Our results also show some differences from those of \cite{mre+26}, reflecting differences in the modeling approaches.

\item We identified 70 potential massive dark companion candidates with $M_2>2\,M_\odot$ (i.e., $M_{2,max}=6.16^{+2.94}_{-1.50}\,M_\odot$). The visible primaries show metallicity and carbon-to-nitrogen abundance distributions broadly consistent with those of the adopted StarFlow sample. These candidates are mainly found in long-period systems ($P_{\rm orb}>100\,\mathrm{d}$), with eccentricities predominantly ranging from 0.1 to 0.6.

\item Comparison with known black hole and pulsar binaries reveals differences in the companion-mass and orbital-period distributions. 11 candidates have estimated companion masses in the $3$--$5\,M_\odot$ range, overlapping the putative compact-object mass gap. These systems may provide useful targets for investigating the poorly constrained mass distribution in this range.

\end{enumerate}

Our results provide new targets for investigating compact-object
populations through evolved-star binaries with potential massive
dark companions, including candidates in the proposed mass-gap
region. Higher-quality multi-epoch spectroscopic observations,
together with complementary independent constraints, will be
important for further verifying the nature of these companions.

\section*{Acknowledgments}
This work was funded by the National Key R\&D Program of China (grant No.2024YFA1611504); the NSFC Grands
Nos. 12503071, 12403077, and 12403041; the Xinjiang Talent Development Fund (No. XJRC-2025-KJ-YJ-CXPT-180); and the Key Laboratory for Radio Astronomy.

This work has made use of data from the European Space Agency (ESA) mission Gaia (www.cosmos.esa.int/gaia), processed by the Gaia Data Processing and Analysis Consortium (DPAC, www.cosmos.esa.int/web/gaia/dpac/consortium).

SDSS is managed by the Astrophysical Research Consortium for the Participating Institutions of the SDSS Collaboration, including Caltech, The Carnegie Institution for Science, Chilean National Time Allocation Committee (CNTAC) ratified researchers, The Flatiron Institute, the Gotham Participation Group, Harvard University, Heidelberg University, The Johns Hopkins University, L'Ecole polytechnique f\'ed\'erale de Lausanne (EPFL), Leibniz-Institut f\"ur Astrophysik Potsdam (AIP), Max-Planck-Institut f\"ur Astronomie (MPIA Heidelberg), Max-Planck-Institut f\"ur Extraterrestrische Physik (MPE), Nanjing University, National Astronomical Observatories of China (NAOC), New Mexico State University, The Ohio State University, Pennsylvania State University, Smithsonian Astrophysical Observatory, Space Telescope Science Institute (STScI), the Stellar Astrophysics Participation Group, Universidad Nacional Aut\'onoma de M\'exico, University of Arizona, University of Colorado Boulder, University of Illinois at Urbana-Champaign, University of Toronto, University of Utah, University of Virginia, Yale University, and Yunnan University.

\bibliography{sample631}{}
\bibliographystyle{aasjournal}

\end{CJK*}
\end{document}